# Personalization of Machine Learning Fear Predictions for Exposure Therapy

***Annika Trapple, Daniel Reiter, Alexander Karner, David Steyrl, Frank Scharnowski***

*Department of Cognition, Emotion and Methods in Psychology, University of Vienna, Vienna, Austria*

## Abstract

Specific phobias are highly prevalent and impose substantial individual and socioeconomic burden. Although exposure-based cognitive behavioral therapy is effective, it remains underutilized and resource-intensive due to high therapist workload. To address these challenges, machine learning was investigated to predict individual fear responses as a basis for automated, personalized exposure stimuli selection.

We applied machine learning to predict fine-grained fear ratings to visual stimuli in 241 spider-fearful individuals (29,908 ratings), focusing on Tabular In-Context Learning (TabICL), a foundation model that incorporates individual calibration ratings without requiring retraining. To assess clinical feasibility, we examined how predictive accuracy improves with increasing calibration data and whether performance is maintained when calibration is restricted to low-intensity stimuli to avoid pre-therapy exposure to distressing stimuli, or when using a small set of readily available predictors, such as age and questionnaire-based spider fear severity.

Individual calibration substantially improved predictive accuracy, with marked gains from just 5–10 ratings. These gains were preserved when calibration was restricted to low-intensity stimuli or when using only a small set of readily available predictors. The benefits of low-intensity calibration were also observed in an independent holdout cohort, supporting generalization to previously unseen individuals. Explainability analyses identified visual stimulus properties as the strongest predictor, followed by spider-fear severity.

These findings demonstrate that TabICL accurately predicts individual fear responses using only minimal, low-intensity pre-assessments, thereby reducing clinical burden without requiring computationally expensive model retraining or pre-treatment exposure to distressing stimuli. This provides a promising foundation for developing AI-assisted tools that support clinicians in planning and personalizing exposure therapy.

# 1. Introduction

Specific phobias, the biggest subgroup of anxiety disorders, are the third most common mental health disorders in the general population (Craske et al., 2017). These disorders lead to considerable personal distress, functional impairment, and substantial societal healthcare costs. Exposure-based cognitive behavioral therapy represents the gold-standard frontline intervention (Odgers et al., 2022). Grounded in the principles of extinction learning and inhibitory regulation, exposure therapy systematically guides patients through confrontation with feared stimuli to disconfirm threat expectancies (Craske et al., 2014; Knowles & Olatunji, 2019). Despite its established empirical efficacy, exposure therapy remains markedly underutilized in routine mental healthcare (Pittig et al., 2019; Racz et al., 2024; Scheveneels et al., 2026). Broad clinical dissemination remains challenging due to low accessibility, high resource burdens, and variability in treatment delivery (Chisholm et al., 2016; Farrell et al., 2013; Pittig et al., 2019).

A central procedural challenge in exposure therapy is to determine a person's fear and avoidance hierarchy, commonly structured along the Subjective Units of Distress Scale (SUDS). To optimize extinction learning while maintaining patient compliance, clinicians assemble a sequence of stimuli tailored to an individual’s personal fear threshold (Knowles & Olatunji, 2019). However, manually mapping an individual’s fear hierarchy is time-consuming, relies heavily on subjective clinical judgment, and is prone to inaccuracies when estimating stimulus-specific fear responses prior to direct confrontation (Rachman, 1994). Furthermore, assessing reactivity to unfamiliar or highly aversive triggers early in treatment may increase anticipatory anxiety, potentially contributing to treatment refusal and premature discontinuation in exposure-based interventions (Fernandez et al., 2015; Issakidis & Andrews, 2004).

Digital mental health technologies, including virtual reality and internet-delivered exposure platforms, have emerged to address access barriers and lessen therapist workload (Bergsnev & Sánchez Laws, 2026; Carl et al., 2019; Reeves et al., 2022; Zimmer et al., 2021). Nevertheless, automated interventions typically rely on rigid, pre-programmed stimulus sequences or population-averaged fear hierarchies (Lindner, Miloff, et al., 2020; Lindner, Rozental, et al., 2020). These static frameworks fail to accommodate the extensive inter-individual variation in stimulus-evoked distress, underscoring the need for algorithmic systems capable of predicting patient-specific fear reactions prior to stimulus presentation.

Supervised machine learning offers a promising approach to personalizing exposure hierarchies by modeling complex associations between psychometric profiles, stimulus characteristics, and subjective distress (Aue et al., 2021; Bălan, Moise, Moldoveanu, et al., 2019; Karner, Obenaus, et al., 2024; Lor et al., 2025; Mahmoudi-Nejad et al., 2024). Yet translating supervised learning into exposure therapy encounters three primary barriers. First, conventional models are data-intensive, whereas clinical applications necessitate minimizing patient assessment burden. Second, training data for calibration should ideally be obtained using low-intensity stimuli to minimize patient distress. Third, established architectures such as linear regressions and gradient-boosted tree ensembles require explicit weight re-estimation and iterative optimization to integrate individual data, introducing computational and infrastructural overhead that limits real-time adaptation in digital therapeutics (Hollmann et al., 2023, 2025).

The present preregistered study addresses these challenges by applying tabular foundation models to predict individual fear responses to phobic stimuli under conditions designed to reflect clinical practice. Tabular foundation models such as Tabular In-Context Learning (TabICL) employ transformer architectures pre-trained on diverse tabular data distributions (Hollmann et al., 2025; Qu et al., 2025). Rather than updating model weights through iterative optimization, TabICL incorporates subject-specific calibration observations without requiring model retraining, enabling rapid adaptation to individual response profiles (Qu et al., 2025). Building on this capacity for rapid individual adaptation, this preregistered study investigated how accurately tabular foundation models can predict fine-grained individual fear ratings to visual phobic stimuli on a continuous 0–100 visual analog scale, and how predictive performance improves with increasing amounts of individual calibration data (5–40 personal ratings). To contextualize the predictive performance of TabICL, we additionally compared it with two established machine learning approaches: generalized linear models and gradient-boosted decision trees.

Further, to mirror clinical practice, we systematically examined whether accurate personalization is preserved under realistic constraints by using exclusively low-intensity stimuli for calibration, thereby limiting patient distress. Finally, we investigated whether predictive accuracy can be maintained when restricting the input features to a small set of readily available clinical variables, potentially reducing the need for extensive psychometric assessments and facilitating implementation in routine clinical practice. The study followed a two-stage design with complementary objectives. First, exploratory cross-validation was used to systematically characterize how calibration quantity, stimulus intensity, and predictor selection influence predictive accuracy, thereby identifying approaches that balance predictive performance with clinical feasibility. Second, an independent confirmatory holdout cohort was used to evaluate the generalizability of the selected low-intensity calibration approach, representing the most clinically relevant condition, to previously unseen individuals. Together, these analyses aimed to evaluate the feasibility of personalized fear prediction under clinically relevant assessment constraints as a basis for developing AI-assisted tools to support clinicians in planning individualized exposure therapy.

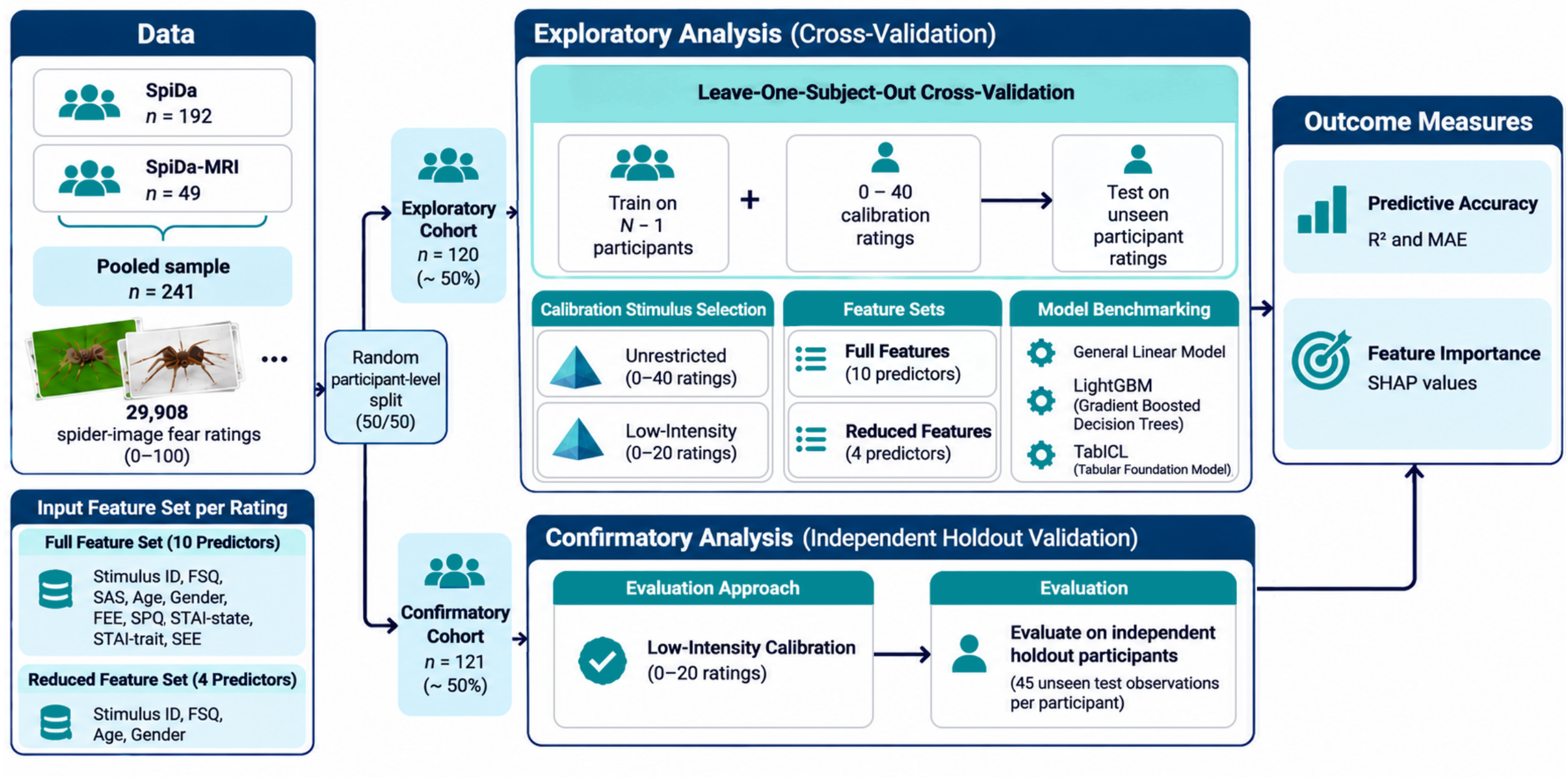

**Figure 1. Overview of the study design and analytical framework.** Fear ratings from 241 spider-fearful participants (29,908 ratings) were pooled from two datasets (SpiDa and SpiDa-MRI) and randomly divided at the participant level into an exploratory cohort (n = 120) and an independent confirmatory holdout cohort (n = 121). In the exploratory phase, leave-one-subject-out cross-validation was used to evaluate the effects of individual calibration (0–40 ratings), calibration stimulus selection (unrestricted versus low-intensity), and predictor selection (full versus reduced feature set) on TabICL performance, with GLM and LightGBM included as benchmarks. In the confirmatory phase, the selected TabICL approach with low-intensity calibration (0–20 ratings) was evaluated in previously unseen participants. Predictive performance was assessed on 45 unseen stimulus ratings per participant using mean absolute error (MAE), $R^2$, and predictor importance using SHAP values.

## 2. Methods

### 2.1 Participants and Datasets

The study protocol was preregistered prior to confirmatory analyses (https://osf.io/qgmvr/). Data used in this study were obtained from two independent open-access cohorts of healthy, German-speaking adults with self-reported fear of spiders and a willingness to overcome it, who completed standardized psychometric assessments and provided trial-by-trial subjective ratings to visual stimuli relevant to spider exposure therapy.

The first sample (SpiDa; Karner, Zhang, et al., 2024) consisted of 192 spider-fearful participants recruited for an online behavioral study investigating fear, disgust, and approach–avoidance dimensions (mean age = 23.4 ± 4.4 years, 77.1% female). Stimuli were drawn from a heterogeneous database of 313 spider-related images (800 × 600 pixels) spanning a wide range of aversive intensities—from cobwebs, cartoon spiders, and small spiders to large spiders (e.g., tarantulas, huntsman spiders), spiders eating prey, and spiders in physical contact with human skin—alongside neutral inanimate control images. In the rating task, each participant evaluated 95 randomly sampled spider images (drawn without replacement from a pool of 313 unique images plus 59 duplicates to assess repeated exposure), interspersed with two neutral images and three attention-check catch trials, yielding an average of 98.4 ± 2.1 image ratings per participant.

The second sample (SpiDa-MRI; Zhang et al., 2024) comprised 49 spider-fearful individuals (mean age = 24.1 ± 3.8 years, 75.5% female) who completed the same psychometric battery alongside behavioral avoidance tests and passive-viewing neuroimaging. For this cohort, a subset of 225 spider-related images was selected from the 313-image database using a whitening transformation and a maximum space-filling design based on prior SpiDa ratings, ensuring that the stimuli maximally and evenly spanned the multidimensional space of fear, disgust, and willingness to approach. Participants completed an online rating task across three counterbalanced blocks of 75 images, providing 225 spider-stimulus ratings per participant.

Across both cohorts, the trial-by-trial rating procedure followed a standardized format: each image was presented for 3 seconds, followed by a 12 second response window in which participants rated the stimulus on three 101-point visual analog scales for subjective fear, disgust, and willingness to approach (0–10 m, anchored from "touch" to "distance").

In total, the pooled dataset comprised 241 participants (mean age = 23.5 ± 4.3 years, 76.8% female) with 29,908 stimulus-level fear observations (124.1 ± 48.9 ratings per participant, on average). The pooled sample was randomly partitioned into two equally sized subsets: an exploratory subset for characterizing calibration strategies and selecting a clinically relevant approach, and an independent confirmatory holdout dataset reserved strictly for evaluating the generalization of that approach.

## 2.2 Measures and Outcome Variables

The primary target outcome was trial-by-trial subjective fear elicited by the spider stimuli, measured on a continuous 101-point visual analog scale ranging from 0 (no fear) to 100 (extreme fear). To predict these subjective fear responses, we included 10 predictors in our models: a stimulus identifier (stim_id) indicating which specific spider image was presented on a given trial, thereby implicitly capturing image-specific visual attributes known to drive aversiveness in this stimulus set—such as spider size, hairiness, proximity, or contact with human skin (Karner, Obenaus, et al., 2024); two demographic variables (age and gender); and seven validated German self-report psychometric sum scores collected prior to the rating tasks. Specifically, these psychometric predictors comprised three measures of spider-fear severity—the Fear of Spiders Questionnaire (FSQ; Szymanski & O’Donohue, 1995), the Spider Phobia Questionnaire (SPQ; Watts & Sharrock, 1984), and the German Spider Fear Screening (Spinnenangst-Screening; SAS; Rinck et al., 2002)—two measures of general anxiety, namely state and trait anxiety assessed via the respective subscales of the German adaptation of the State-Trait Anxiety Inventory ($STAI_{state}$ and $STAI_{trait}$; Laux et al., 1981), and two measures of disgust, capturing disgust propensity via the Questionnaire for the Assessment of Disgust Propensity (Fragebogen zur Erfassung der Ekelempfindlichkeit; FEE; Schienle et al., 2002) and disgust sensitivity via the Scale for the Assessment of Disgust Sensitivity (Skala zur Erfassung der Ekelsensitivität; SEE; Schienle et al., 2010).

## 2.3 Model Architectures and In-Context Learning

Model implementation and out-of-sample inference were conducted within the open-source oosi framework (https://github.com/univiemops). The primary focus was on Tabular In-Context Learning (TabICL; Qu et al., 2025), an open-source, transformer-based tabular foundation model with publicly available model weights, training code, and synthetic data generation procedures. TabICL incorporates individual calibration data directly into the prediction process, allowing predictions to be adapted to each patient without retraining the model or modifying its parameters.

To contextualize its predictive performance, we additionally evaluated two established approaches as benchmarks: Generalized Linear Models (GLMs), providing an interpretable, parametric reference for linear associations, and Gradient Boosted Decision Trees (GBDTs), implemented via LightGBM, to capture nonlinear relationships and interactions through tree ensembles. Hyperparameters for both benchmark families were tuned within an inner cross-validation loop using RandomizedSearchCV (n_iter = 100) (Pedregosa et al., 2011) paired with a RepeatedGroupKFold scheme (n_splits = 5, n_repeats = 6). Participant ID was used as a grouping variable to prevent using data of a participant in the training and testing set at the same time and therefore to prevent data leakage. For the linear models, the search sampled regularization strength (alpha drawn log-uniformly from [0.01, 100]) and the elastic-net mixing ratio (l1_ratio drawn uniformly from [0, 1]). For the LightGBM models, num_leaves was set to 100, learning_rate to 0.01, and n_estimators to 1000, while RandomizedSearchCV sampled colsample_bytree uniformly from [0, 1], extra_trees from [True, False], and path_smooth log-uniformly from [0.1, 100].

## 2.4 Personalization Regimes and Clinical Constraints

To investigate how individual calibration improves predictive accuracy, we purposefully break the strict separation of participant data into training and testing sets while keeping test ratings strictly unseen. Specifically, we evaluated models using increasing numbers of personal fear ratings (0 to 40, in steps of 5) from the target person in the training set, with $n = 0$ representing the *Uncalibrated Baseline*.

To evaluate the feasibility of personalization under clinically relevant assessment constraints, we examined three exploratory calibration conditions. In the *Unrestricted Calibration* condition, individual calibration fear ratings were randomly selected from the full range of stimuli rated by the target person, including those potentially eliciting high levels of fear. Although presenting highly distressing stimuli during initial calibration is not clinically desirable, this condition provided an unrestricted benchmark for evaluating the performance of more clinically feasible calibration approaches. In the *Low-Intensity Calibration* condition, only the ratings of stimuli associated with the lowest average fear responses were used for calibration. These stimuli were identified based on ratings from the training participants, excluding the participant being evaluated to avoid data leakage. In this condition, calibration was capped at $n = 20$ ratings, as including more calibration samples would necessitate incorporating progressively higher-scoring and more distressing stimuli, thereby undermining the intended low-intensity character of the calibration set. This condition assessed whether personalization remained effective without exposing participants to moderate or high-intensity stimuli, representing a more clinically feasible approach that minimizes patient distress during initial assessment. Finally, in the *Reduced-Feature* condition, predictors were limited to four readily available clinical variables, namely stimulus identifier, FSQ score, age, and gender, to investigate whether accurate predictions could be obtained with minimal psychometric assessment under clinically feasible conditions. Two reduced-feature models were evaluated at $n = 20$ calibration ratings: unrestricted and low-intensity calibration. The latter represents the most clinically feasible approach, combining reduced assessment burden with calibration restricted to low-intensity stimuli to minimize patient distress.

## 2.5 Validation Framework, Performance Metrics, and Explainability

Validation: To ensure robust evaluation and prevent data leakage, the validation framework was structured into two distinct phases: (1) Exploratory Characterization (Cross-Validation): Within the exploratory subset, leave-one-subject-out cross-validation was used to examine calibration-size trajectories, unrestricted versus low-intensity calibration, reduced feature models, and comparison between model architectures. In each fold, models were trained on data from N-1 exploratory participants combined with the n individual calibration samples from the remaining target participant. Performance was then evaluated exclusively on the remaining unseen ratings of that held-out subject. (2) Independent Holdout Validation: To rigorously test generalizability, we selected TabICL with low-intensity calibration as the most clinically viable approach that preserved most of the predictive accuracy and evaluated its predictive performance in an independent holdout sample of previously unseen participants. Consistent with the exploratory low-intensity regime (Section 2.4), holdout calibration was evaluated from $n = 0$ (uncalibrated baseline) up to a maximum of $n = 20$ low-intensity ratings, ensuring that the calibration set remained restricted to low-distress stimuli. This independent evaluation assessed whether the benefits of individual calibration observed during exploratory cross-validation generalized to previously unseen participants. To ensure comparability across participants and calibration conditions, predictive performance was evaluated using 45 unseen ratings per participant.

Performance Metrics: Model predictive accuracy was evaluated using two primary metrics on the 0–100 fear scale: (1) Mean Absolute Error (MAE), measuring the average magnitude of prediction errors. (2) Explained Variance ($R^2$), measuring the proportion of rating variance accounted for by the model. To prevent individual distribution skews from distorting aggregate estimates, we tracked both the mean and median across participants. To assess the extent to which clinically constrained calibration preserves predictive performance, we applied two preregistered criteria: retention of at least 80% of the unrestricted model's median $R^2$ and an increase in median MAE of no more than 10 points on the 0–100 fear rating scale. These criteria were defined as study-specific benchmarks rather than clinically validated non-inferiority margins, given the absence of established thresholds for individual fear prediction accuracy (European Medicines Agency, 2025; Piaggio et al., 2012).

Model Explainability: To quantify the contributions of individual predictors and their interactions to model predictions, we calculated Shapley Interaction Indices across all held-out participants using the shapiq package (S. Lundberg & Lee, 2017; Muschalik et al., 2024). This analysis allowed us to assess the relative importance of stimulus identity, psychometric measures, and demographic variables in predicting individual fear responses.

# 3. Results

## 3.1 Uncalibrated Baseline Performance

In the absence of subject-specific calibration data ($n = 0$), models demonstrated limited capacity to predict individual fear responses on out-of-sample subjects (Figure 1). TabICL achieved an uncalibrated median $R^2$ of 20.9% and an MAE of 23.51.

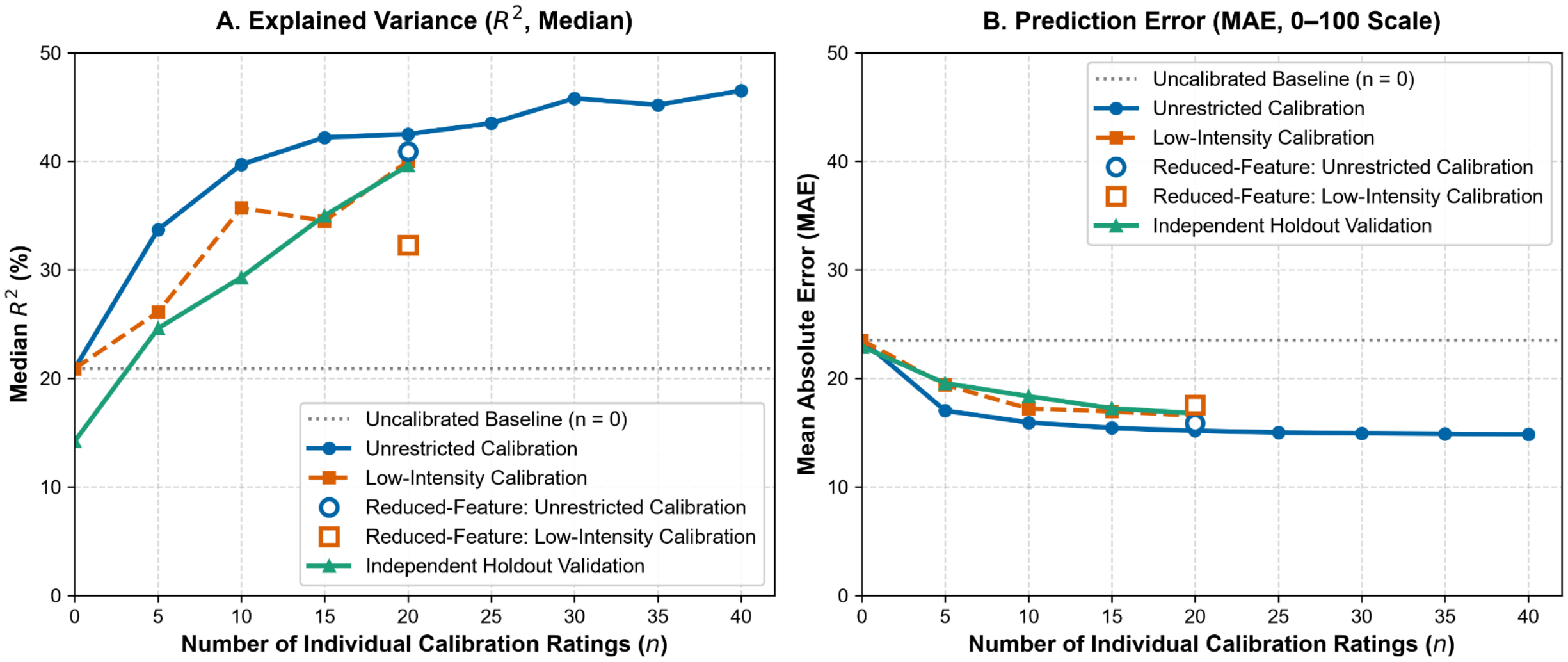

Figure 1. Effects of individual calibration on predictive performance. (A) Median explained variance ($R^2$) and (B) mean absolute error (MAE) on the 0–100 fear rating scale as a function of the number of individual calibration ratings ($n$ = 0–40). Performance is shown for unrestricted calibration (randomly selected stimuli; blue circles) and low-intensity calibration (stimuli with the lowest average fear ratings; orange squares), both using the full predictor set. Reduced-feature models using only stimulus identifier, spider-fear severity (FSQ), age, and gender were evaluated at $n = 20$ under unrestricted (open blue circles) and low-intensity (open orange squares) calibration. Green triangles represent low-intensity calibration in the independent confirmatory holdout cohort (Independent Holdout Validation). Higher $R^2$ and lower MAE indicate better predictive performance. The horizontal dotted lines indicate the uncalibrated baseline performance ($n = 0$). Low-intensity calibration was limited to a maximum of 20 ratings because including additional stimuli would progressively increase the fear intensity of the calibration set, undermining its intended low-distress character.

## 3.2 Personalization Trajectories and Low-Intensity Calibration

Incorporating personal calibration ratings substantially improved the predictive performance of TabICL (Figure 1). Under unrestricted calibration, TabICL demonstrated substantial gains: median $R^2$ rose from 20.9% at baseline to 33.7% with $n = 5$ ratings (MAE = 17.02) and reached 42.5% at $n = 20$ (MAE = 15.17). Performance gains plateaued beyond $n = 20$, reaching a median $R^2$ of 46.5% (MAE = 14.85) at $n = 40$.

Crucially, under the low-intensity calibration condition, in which calibration was restricted to low-fear stimuli, TabICL retained high predictive accuracy across all evaluation points. At $n = 10$, TabICL attained a median $R^2$ of 35.7% (MAE = 17.22), advancing to 40.0% (MAE = 16.55) at $n = 20$. Comparing low-intensity calibration with unrestricted calibration at $n = 20$, the former retained 94.1% of the explained variance (40.0% vs. 42.5%) while MAE increased only slightly by 1.38 points (16.55 points vs. 15.17 points). This performance met both preregistered performance-retention criteria ($\geq$ 80% retained $R^2$; MAE increase $\leq$10), suggesting that accurate individualized fear predictions can be achieved without exposing participants to moderate- or high-distress stimuli during calibration.

### 3.3 Predictive Performance Under Reduced-Feature Conditions

Evaluating the reduced-feature condition at $n = 20$, where predictors were restricted to stimulus ID, the Fear of Spiders Questionnaire (FSQ), age, and gender, showed that TabICL retained substantial predictive accuracy under unrestricted and low-intensity calibration (Figure 1). Under unrestricted calibration, the reduced-feature model achieved a median $R^2$ of 40.9% and an MAE of 15.87, retaining 96.2% of the explained variance of the corresponding full-feature model ($R^2$ = 42.5%, MAE = 15.17). Under low-intensity calibration, the reduced-feature model achieved a median $R^2$ of 32.3% and an MAE of 17.53, retaining 80.8% of the explained variance of the corresponding full-feature model ($R^2$ = 40.0%, MAE = 16.55). Both reduced-feature configurations outperformed the uncalibrated baseline ($R^2$ = 20.9%, MAE = 23.51). Overall, both reduced-feature configurations maintained substantial predictive accuracy despite relying on only four readily available predictors.

### 3.4 Confirmatory Holdout Generalization

The independent holdout analysis evaluated the generalization of TabICL with low-intensity calibration, which preserved most of the predictive accuracy during the exploratory phase while minimizing assessment-related distress. The improvements in predictive performance observed in the exploratory sample were also evident in the independent holdout sample. Starting from an uncalibrated holdout baseline of median $R^2$ = 14.2% (MAE = 22.92), low-intensity calibration increased median $R^2$ to 24.6% at $n = 5$ (MAE = 19.54), 29.3% at $n = 10$ (MAE = 18.35), 35.0% at $n = 15$ (MAE = 17.24), and 39.6% at $n = 20$ (MAE = 16.77) (Figure 1). These findings support the generalizability of individualized fear predictions based on low-intensity calibration to previously unseen participants.

### 3.5 Predictor Importance and Explainability

Global Shapley Interaction analyses indicated that stimulus properties, represented by the stimulus ID, capturing differences in fear responses associated with individual images, were the primary predictor of subjective fear ratings across all model configurations and calibration conditions (Figure 2). Trait-level predictors provided secondary contributions, particularly spider fear severity (FSQ and SAS), followed by age and disgust propensity (FEE). In the reduced-feature model, which included only stimulus ID, FSQ score, age and gender, the relative importance of FSQ and age increased, while stimulus identity remained the strongest predictor.

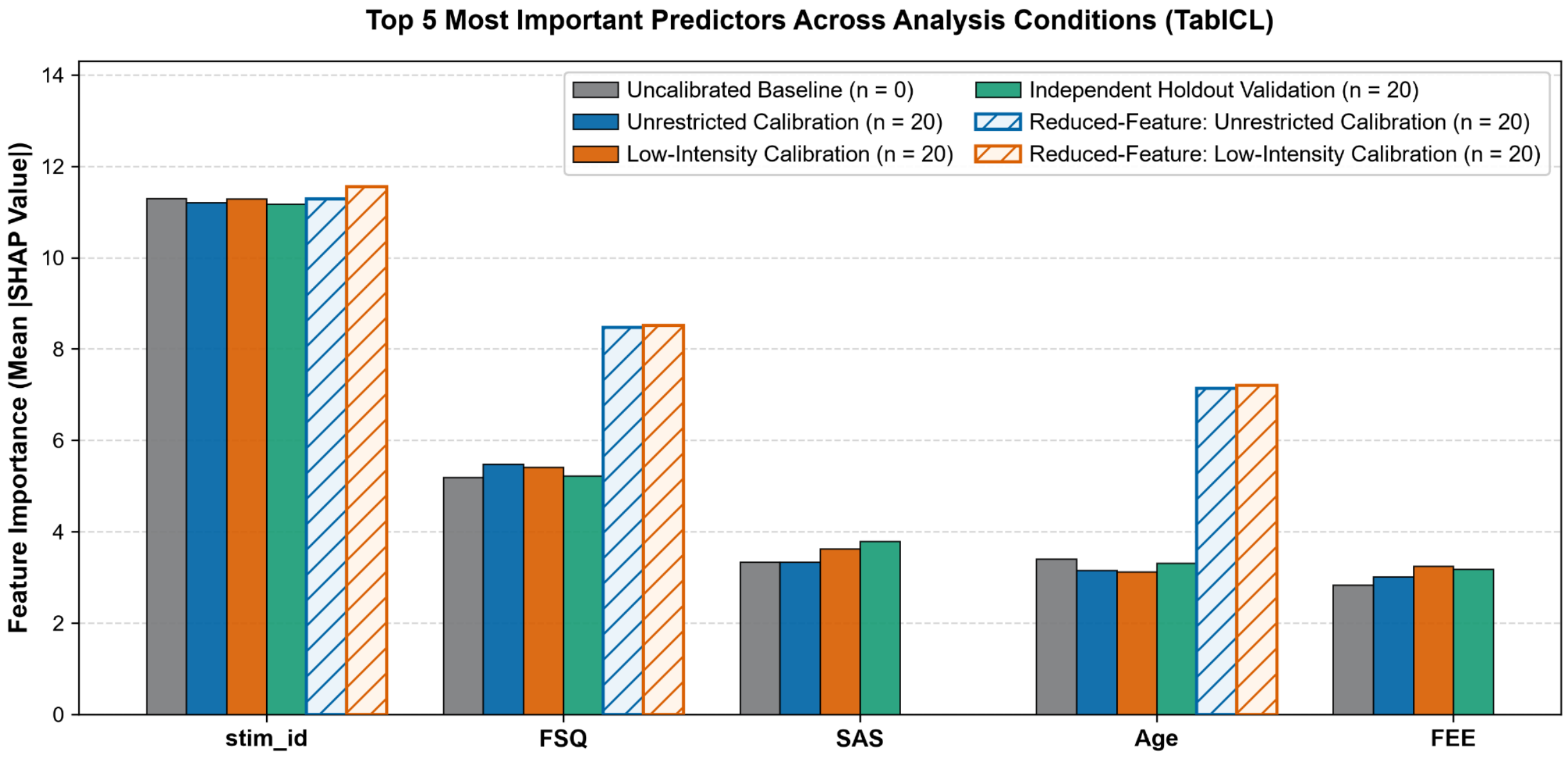

Figure 2. Importance of the five most influential predictors of individual fear ratings across evaluation conditions. Predictor importance was quantified using mean absolute SHAP values for the uncalibrated baseline ($n = 0$; grey), unrestricted calibration ($n = 20$; blue), low-intensity calibration ($n = 20$, orange), independent confirmatory holdout evaluation with low-intensity calibration ($n = 20$, green), and reduced-feature conditions ($n = 20$) with unrestricted (hatched blue) and low-intensity (hatched orange) calibration. Higher SHAP values indicate greater contributions to model predictions. Stimulus identity (stim_id) consistently showed the highest importance across conditions, followed by the Fear of Spiders Questionnaire (FSQ). The reduced-feature models included only stimulus ID, FSQ, age, and gender; SAS and FEE were therefore excluded from these configurations.

Stimulus identity contributed strongly to predictions, but the color coding of its SHAP values is not interpretable because stimulus identifiers are categorical labels without a meaningful numerical ordering (Figure 3). Higher scores on spider-fear questionnaires (FSQ and SAS) were generally associated with positive SHAP values, indicating higher predicted fear ratings, whereas lower scores were associated with negative SHAP values, indicating lower predicted fear ratings. Younger age was generally associated with higher predicted fear ratings. Higher disgust propensity (FEE) and state anxiety (STAI_state) scores were also associated with higher predicted fear ratings, although their contributions were less pronounced than those of spider-fear severity.

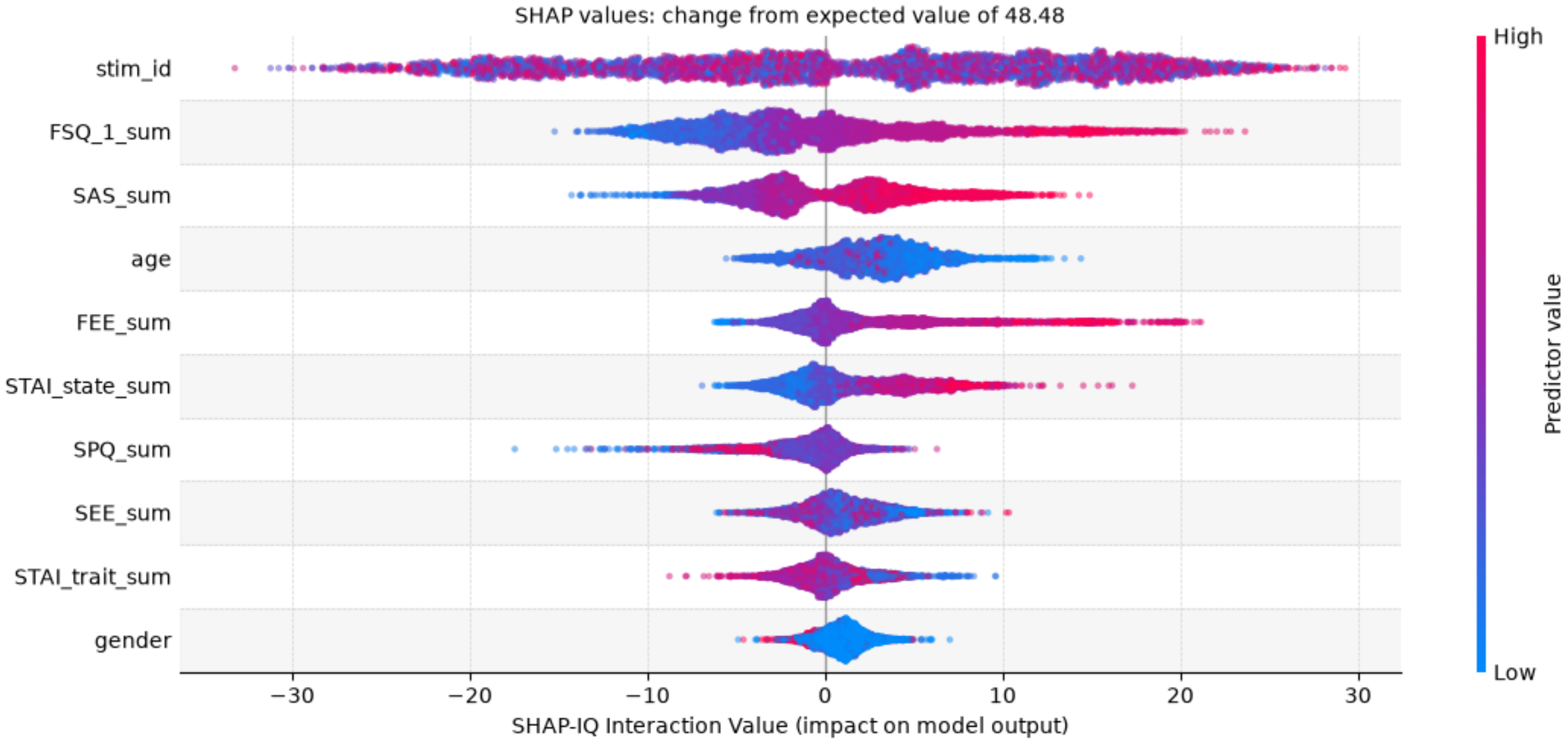

Figure 3. Direction and magnitude of predictor contributions to fear ratings predicted by the TabICL model in the independent holdout validation at $n = 20$ low-intensity calibration ratings . Each dot represents the SHAP value of an individual observation. Positive SHAP values indicate contributions that increase predicted fear relative to the model's expected prediction, whereas negative values indicate contributions that decrease predicted fear. Colors represent predictor values, ranging from low (blue; e.g., female) to high (red; e.g., male). For example, higher FSQ scores (red dots) are generally associated with positive SHAP values, indicating increased predicted fear, whereas lower FSQ scores (blue dots) tend to have negative SHAP values, indicating decreased predicted fear. For stimulus identity (stim_id), the colors have no meaningful interpretation because image identifiers are categorical labels. Predictors are ranked by their mean absolute SHAP values. This figure displays main predictor effects only; the full SHAP beeswarm plot including all pairwise feature interactions is provided in Supplementary Figure 1. FSQ = Fear of Spiders Questionnaire; SAS = Spinnenangst-Screening; FEE = Questionnaire for the Assessment of Disgust Propensity; STAI = State-Trait Anxiety Inventory; SPQ = Spider Phobia Questionnaire; SEE = Scale for the Assessment of Disgust Sensitivity.

### 3.6 Comparison of Predictive Performance Across Model Architectures

To contextualize the performance of TabICL, we compared its predictive accuracy with GLMs and LightGBM. Without individual calibration, all three approaches showed comparable performance, with median $R^2$ values of 20.9% for TabICL, 20.5% for GLMs, and 19.4% for LightGBM (MAE = 23.51, 22.88, and 22.78, respectively). Individual calibration improved predictive accuracy for TabICL and LightGBM, whereas GLMs showed only modest improvements. With 20 calibration ratings, TabICL achieved a median $R^2$ of 42.5% (MAE = 15.17), compared with 41.7% (MAE = 15.67) for LightGBM and 23.9% (MAE = 22.70) for GLMs. Thus, TabICL and LightGBM achieved similar predictive performance, although TabICL incorporated individual calibration data without requiring model retraining. Complete predictive accuracy results across all model architectures (GLM, LightGBM, and TabICL), calibration sizes, and feature-set conditions—are reported in Supplementary Table 1.

# 4. Discussion

This study demonstrates that machine learning models can accurately predict fine-grained individual fear responses to visual phobic stimuli and that predictive accuracy improves substantially with as few as 5 to 10 individual calibration ratings. Exploratory analyses showed that these improvements were largely preserved when calibration was restricted to low-intensity stimuli, thereby avoiding the need to expose participants to highly distressing stimuli during initial assessment (Figure 1). Furthermore, predictive accuracy was largely maintained when restricting the predictors to a small set of readily available clinical variables like basic demographic information and a brief spider-fear questionnaire. The benefits of low-intensity calibration were also observed in an independent confirmatory holdout cohort, supporting the generalizability of individualized fear prediction using low-intensity calibration. Together, these findings suggest that accurate algorithmic personalization of fear predictions is achievable with modest assessment requirements, even when calibration is restricted to low-intensity stimuli.

## 4.1 Personalization with Minimal Individual Calibration

Previous studies have demonstrated the potential of machine learning to predict individual fear responses using psychometric, cognitive, and physiological information (Aue et al., 2021; Bălan, Moise, Petrescu, et al., 2019; Baldini et al., 2022). However, whereas the previous approaches focused on classifying fear states or predicting subjective fear at a more aggregated level, the present study predicts continuous, stimulus-specific fear ratings for individual participants. Furthermore, the current findings demonstrate that predictive accuracy can be substantially improved with only a few personal calibration ratings. This suggests that population-level models capture general patterns of fear responses but cannot fully account for inter-individual differences in stimulus-evoked distress. Even limited information about an individual's responses appears sufficient to improve predictions for other stimuli, highlighting the value of subject-specific calibration.

Importantly, the greatest improvements occurred with the first few calibration ratings, followed by diminishing gains as additional ratings were incorporated (Figure 1). This suggests that effective personalization may be achievable without extensive individual assessments, potentially reducing the burden of constructing individualized exposure hierarchies. From a methodological perspective, TabICL offers an additional advantage by incorporating new calibration observations directly into its predictive context without requiring model retraining (Qu et al., 2025). This is consistent with recent advances in tabular foundation models that enable predictions from limited labeled data (Hollmann et al., 2025). Although LightGBM achieved similar predictive performance in our analyses, incorporating new individual ratings into conventional machine learning models generally requires retraining, which can be computationally demanding and time-consuming. In contrast, TabICL incorporates additional ratings without retraining the model, enabling rapid adaptation as new patient information becomes available. This computational advantage could support real-time updating of individualized fear predictors in future adaptive exposure systems.

## 4.2 Clinically Feasible Calibration and Generalizability

Beyond minimizing the number of calibration ratings, clinical feasibility also depends on limiting patient distress during initial assessment. Our findings demonstrate that calibration using only low-intensity stimuli preserves most of the predictive accuracy achieved with unrestricted calibration, enabling estimation of individual fear responses to more distressing stimuli without presenting them beforehand (Figure 1). This could facilitate personalized exposure planning while minimizing assessment-related distress. Importantly, the benefits of low-intensity calibration were also observed in an independent holdout cohort, supporting generalization to previously unseen individuals. Nevertheless, the clinical significance of the remaining prediction error requires consideration. An exploratory analysis of repeated stimulus presentations in the independent SpiderPhy dataset (Lor et al., 2025) revealed a mean absolute difference of approximately 10 points between repeated fear ratings of identical images by the same individual on a 0–100 scale. Although this within-subject variability is not directly comparable to out-of-sample prediction error across individuals in the present study, it provides a useful reference for interpreting the approximately 17-point MAE observed when predicting fear responses in previously unseen individuals in the independent holdout cohort following low-intensity calibration.

Another important consideration for clinical implementation is the amount of patient information required. Previous research has demonstrated the value of combining diagnostic, cognitive, and physiological measures for individual fear prediction (Aue et al., 2021; Bălan, Moise, Petrescu, et al., 2019). However, our exploratory analyses showed that individualized fear predictions remained substantially more accurate than the uncalibrated baseline when using only stimulus identity, spider-fear severity (FSQ), age, and gender, even when combined with low-intensity calibration (Figure 1). Together, these findings suggest that personalized fear prediction could be integrated into clinical workflows with relatively modest assessment requirements. Such approaches may help address practical barriers to implementing individualized exposure interventions (Bergsnev & Sánchez Laws, 2026; Lindner, Rozental, et al., 2020; Pittig et al., 2019; Zimmer et al., 2021).

### 4.3 Predictors of Individual Fear Responses

Beyond identifying how much individual information is required for accurate predictions, our analyses also provide insights into which predictors contribute most strongly to individual fear responses. The explainability analyses revealed that stimulus identity was consistently the most influential predictor of individual fear responses across all model configurations (Figure 2). This finding highlights the importance of stimulus-specific information and is consistent with previous research showing that visual characteristics of spiders, including body size, hairiness, and other perceptual features, influence fear and aversiveness (Cranshaw, 2006; Davey, 1991; Frumento et al., 2024; Karner, Obenaus, et al., 2024; Lindner et al., 2019; Zvaríková et al., 2021). More recent work has also demonstrated the relevance of individual mental representations of fear-related stimuli (Cavanagh & Davey, 2001; Hebart et al., 2020; Zhang et al., 2026). However, because our models represented stimuli through categorical image identifiers rather than their visual content, the present findings do not identify which visual characteristics account for differences in predicted fear.

Among the psychometric predictors, spider-fear severity, measured by the FSQ, was the most important. This is consistent with previous evidence linking spider-fear severity to subjective fear responses elicited by spider-related stimuli (Aue et al., 2021; Polák et al., 2022). General anxiety and disgust-related measures contributed less prominently, although both constructs have previously been implicated in spider fear and avoidance (Olatunji et al., 2009; Olatunji & Deacon, 2008). The relatively lower importance of these measures suggests that they provided less additional predictive information in the presence of spider-specific fear measures and stimulus identity, rather than indicating that they are psychologically irrelevant.

Importantly, the overall pattern of predictor importance remained similar across the uncalibrated, low-intensity calibration, and independent holdout conditions, suggesting a consistent predictive structure across these analyses. In the reduced-feature condition, the relative importance of FSQ and age increased when other psychometric predictors were excluded. This likely reflects a redistribution of predictive information among the remaining variables rather than stronger underlying associations. Together with the largely preserved predictive performance of the reduced-feature model, these findings suggest that stimulus-specific information combined with a brief measure of individual fear severity may be sufficient for clinically feasible personalization. Nevertheless, SHAP values quantify the contributions of individual predictors to model outputs and should not be interpreted as evidence of causal relationships (Aas et al., 2021; S. M. Lundberg et al., 2020).

## 4.4 Towards Adaptive and Continuously Learning Exposure Therapy

The present findings provide a basis for developing future systems that integrate individualized fear predictions into exposure therapy. In principle, patient age and stimulus identifiers would already be known, while spider-fear severity could be assessed using the brief FSQ or a comparable questionnaire during initial clinical screening. A small number of additional ratings of low-intensity stimuli could then be used to generate an initial personalized fear hierarchy. As treatment progresses, subsequent fear ratings could be incorporated to dynamically update predictions and support individualized stimulus selection.

Such an approach could contribute to the development of adaptive exposure systems that continuously adjust to individual patient responses. Previous studies have demonstrated the potential of machine learning to estimate fear intensity from physiological signals and adapt exposure scenarios accordingly (Bălan et al., 2020). More recently, reinforcement learning has been used to personalize virtual spider stimuli based on individual physiological responses (Mahmoudi-Nejad et al., 2024), while other approaches have combined physiological monitoring with adaptive virtual exposure environments (Mohamed et al., 2025). Building on these developments, future systems could integrate predicted fear responses with subjective ratings, behavioral measures, and physiological signals within a closed-loop framework, continuously informing stimulus selection as the patient's emotional state changes (Baldini et al., 2022; Frumento et al., 2026). Such applications are increasingly being investigated in AI-assisted exposure therapy, although their clinical effectiveness remains to be established (Bergsnev & Sánchez Laws, 2026).

However, accurately predicting subjective fear does not necessarily identify the exposure stimuli that will produce the greatest therapeutic benefit. Contemporary models of exposure therapy emphasize inhibitory learning and the violation of threat expectancies rather than fear reduction alone (Craske et al., 2014; Knowles & Olatunji, 2019). Consequently, future adaptive systems should not simply aim to maintain a predefined level of distress but should consider how stimulus selection can optimize therapeutic learning. This may require integrating individual fear predictions with measures of expectancy violation, avoidance behavior, and changes in fear responses over successive exposures. Importantly, the proposed framework could also be adapted to predict other clinically relevant outcomes, such as expectancy violation, provided suitable training data are available, thereby extending its potential beyond fear prediction toward optimizing therapeutic learning.

Beyond supporting clinical decision-making, adaptive exposure systems could eventually enable scalable, low-threshold interventions that complement therapist-guided treatment and improve access to evidence-based care, particularly for individuals facing geographical, financial, or healthcare-related barriers (Carl et al., 2019; Chisholm et al., 2016; Lindner, Miloff, et al., 2020; Morland et al., 2020; Zimmer et al., 2021). By reducing barriers to accessing individualized exposure interventions, such approaches might also facilitate earlier treatment of subclinical fears, potentially preventing progression to more severe symptoms.

## 5. Limitations

Several limitations warrant consideration. Although our pooled cohort was well-powered ($N = 241$, ~30,000 ratings), participants were predominantly young adult women with self-reported spider fear rather than clinically diagnosed spider phobia. While the higher proportion of female participants reflects the greater prevalence of spider phobia among women (Polák et al., 2022; Veale et al., 2025; Wardenaar et al., 2017), the generalizability of our findings to clinical populations remains to be established. However, the pooled dataset combined participants from two independent studies and covered a broad range of spider-fear severity. Despite this heterogeneity, the benefits of individual calibration were also observed in an independent holdout cohort, suggesting that the approach is robust across individuals with varying levels of spider fear. Predictive accuracy, particularly in terms of absolute prediction error, likely improves in more homogeneous clinical samples with elevated spider-fear severity. Another limitation is that our models identified each visual stimulus using a unique image identifier, without considering its actual visual content. Consequently, the models could learn how frightening a particular image tends to be, but could not directly generalize these predictions to new images. Future studies could address this limitation by incorporating computer vision methods, such as deep convolutional networks or vision transformers, to extract relevant visual features from images (Dosovitskiy et al., 2021; LeCun et al., 2015). Integrating these features into the models could enable the prediction of individual fear responses to novel stimuli that have not previously been rated by other participants (Conwell et al., 2025; Kragel et al., 2019; Pegler et al., 2026). Finally, the clinical utility of the proposed approach remains untested. Although our findings establish the feasibility of individualized fear prediction under clinically relevant assessment constraints, prospective studies are required to evaluate its usability, acceptability, and safety, as well as its therapeutic efficacy across therapist-guided and self-guided settings.

## 6. Conclusion

This study demonstrates that machine learning can predict individual fear responses to phobic stimuli with substantial improvements in accuracy following minimal personal calibration. Importantly, predictive performance was largely preserved when calibration was restricted to low-intensity stimuli and when using only a small set of readily available predictors. Independent holdout validation further supported the generalizability of low-intensity calibration to previously unseen individuals. Together, these findings provide a promising foundation for developing AI-assisted tools that enable automated, personalized stimulus selection and adaptive exposure planning, support clinical decision-making, and ultimately improve the accessibility of individualized exposure therapy.

## CRediT authorship contribution statement

**Annika Trapple:** Conceptualization, Data curation, Formal analysis, Investigation, Methodology, Project administration, Software, Visualization, Writing – original draft, Writing – review & editing. **Daniel Reiter:** Methodology, Writing – review & editing. **Alexander Karner:** Conceptualization, Data curation, Methodology. **David Steyrl:** Conceptualization, Formal analysis, Investigation, Methodology, Project administration, Software, Writing – review & editing. **Frank Scharnowski:** Conceptualization, Funding acquisition, Project administration, Resources, Supervision, Writing – review & editing.

## Declaration of competing interest

The authors declare that they have no known competing financial interests or personal relationships that could have appeared to influence the work reported in this paper.

## Declaration of generative AI and AI-assisted technologies in the manuscript preparation process

During the preparation of this work the author(s) used Gemini (Google) to refine Python visualization scripts, and improve the consistency, clarity and language of the manuscript. After using this tool/service, the author(s) reviewed and edited the content as needed and take(s) full responsibility for the content of the published article.

## Acknowledgements

This research was funded by the Austrian Research Promotion Agency (FFG), Project Nos. 927913 & 887474. The authors thank Filip Melinscak, Dominik Pegler, Mengfan Zhang, Kathrin Kostorz and Katarina Lodrant for their helpful feedback and discussions during the preparation of this manuscript.

## Supplementary Material

# Personalization of Machine Learning Fear Predictions for Exposure Therapy

***Annika Trapple, Daniel Reiter, Alexander Karner, David Steyrl, Frank Scharnowski***

*Department of Cognition, Emotion and Methods in Psychology, University of Vienna, Vienna, Austria*

### 1. Supplementary Table 1

| | **Median $R^2$** | | | | **MAE** | | |
|---|---|---|---|---|---|---|---|
| ***n*** | **GLM** | **LightGBM** | **TabICL** | ***n*** | **GLM** | **LightGBM** | **TabICL** |
| **Exploratory Analysis (Cross-Validation)** | | | | | | | |
| **Uncalibrated Baseline** | | | | | | | |
| | 20.5 | 19.4 | 20.9 | 0 | 22.88 | 22.78 | 23.51 |
| **Unrestricted Calibration** | | | | | | | |
| 5 | 21.0 | 32.9 | 33.7 | 5 | 22.82 | 18.13 | 17.02 |
| 10 | 22.1 | 34.8 | 39.7 | 10 | 22.78 | 17.07 | 15.94 |
| 15 | 22.8 | 39.0 | 42.2 | 15 | 22.71 | 15.98 | 15.43 |
| 20 | 23.9 | 41.7 | 42.5 | 20 | 22.70 | 15.67 | 15.17 |
| 25 | 20.6 | 41.3 | 43.5 | 25 | 22.61 | 15.55 | 15.01 |
| 30 | 23.6 | 42.7 | 45.8 | 30 | 22.64 | 15.33 | 14.94 |
| 35 | 24.3 | 43.9 | 45.2 | 35 | 22.67 | 15.25 | 14.90 |
| 40 | 24.8 | 43.0 | 46.5 | 40 | 22.55 | 15.24 | 14.85 |
| **Low-Intensity Calibration** | | | | | | | |
| 5 | 21.0 | 24.4 | 26.1 | 5 | 22.83 | 20.25 | 19.39 |
| 10 | 22.1 | 30.8 | 35.7 | 10 | 22.89 | 19.05 | 17.22 |
| 15 | 23.1 | 32.0 | 34.5 | 15 | 22.81 | 18.30 | 16.95 |
| 20 | 23.4 | 40.9 | 40.0 | 20 | 22.80 | 17.47 | 16.55 |
| **Feature-Reduced Unrestricted Calibration** | | | | | | | |
| 20 | 16.9 | 17.0 | 40.9 | 20 | 22.71 | 22.91 | 15.87 |
| **Feature-Reduced Low-Intensity Calibration** | | | | | | | |

| | | | | | | | | |
|---|---|---|---|---|---|---|---|---|
| 20 | 15.9 | 9.6 | 32.3 | | 20 | 22.76 | 23.23 | 17.53 |
| **Confirmatory Holdout Validation** | | | | | | | | |
| **Low-Intensity Calibration** | | | | | | | | |
| 5 | 15.8 | 17.8 | 24.6 | | 5 | 21.81 | 20.31 | 19.54 |
| 10 | 16.0 | 24.8 | 29.3 | | 10 | 21.76 | 19.46 | 18.35 |
| 15 | 15.8 | 27.8 | 35.0 | | 15 | 21.69 | 18.68 | 17.24 |
| 20 | 15.5 | 31.9 | 39.6 | | 20 | 21.67 | 18.22 | 16.77 |

Supplementary Table 1. Complete predictive accuracy across all model architectures (GLM, LightGBM, and TabICL), validation stages, calibration regimes, calibration sample sizes ($n$), and feature sets. Performance is reported on the 0–100 fear rating scale using mean explained variance ($R^2$, in %) and mean absolute error (MAE) across participants.

## 2. Supplementary Figure 2

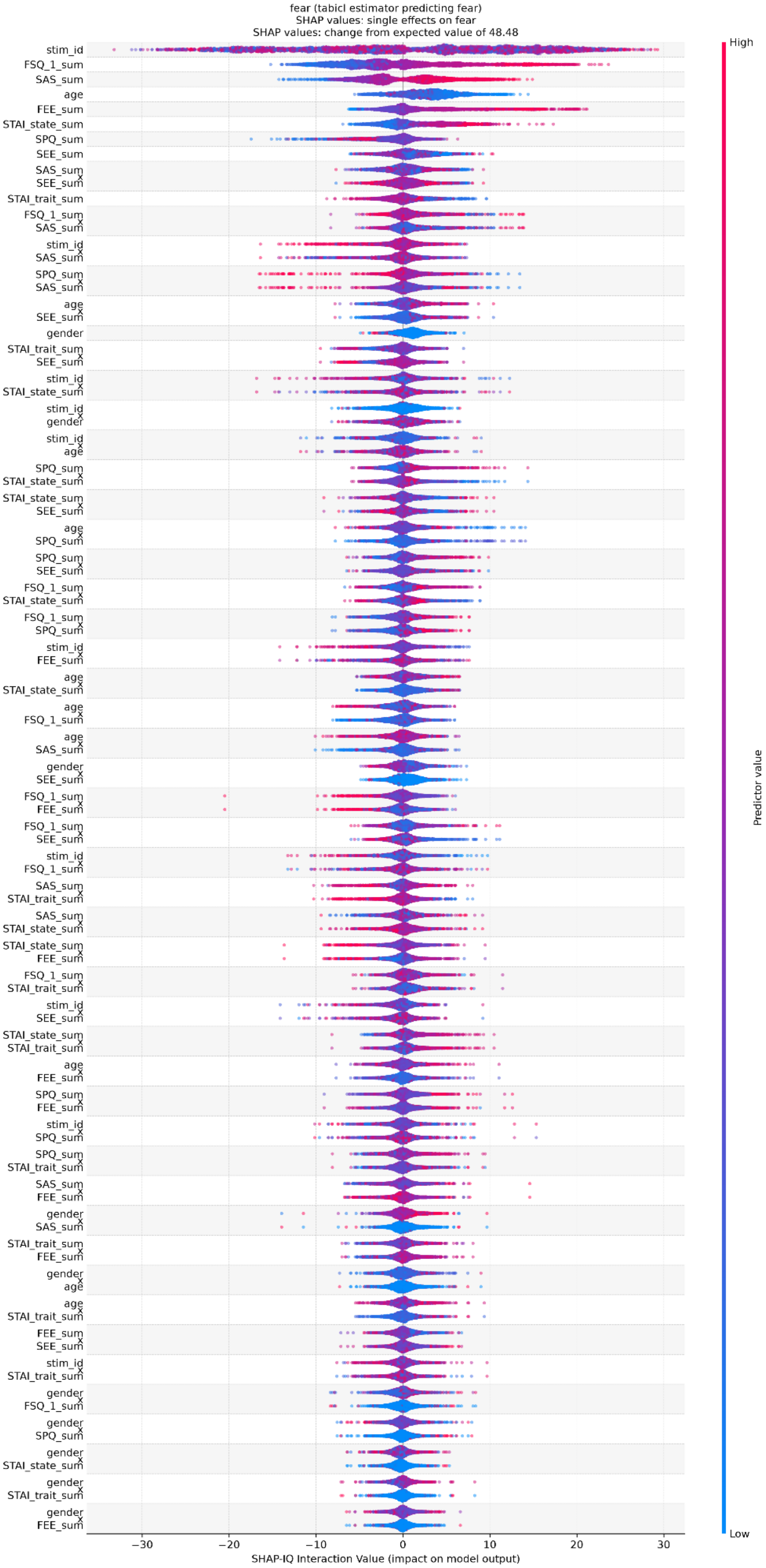

Supplementary Figure 1. Full Shapley Interaction Index (shapiq) beeswarm plot including main effects and pairwise feature interactions for TabICL predictions in the independent holdout validation at $n = 20$ low-intensity calibration ratings. Each dot represents an individual test observation, colored from low (blue; e.g., female = 0) to high (red; e.g., male = 1) feature values. Features and interaction terms are ranked from top to bottom by their mean absolute SHAP interaction value.